\documentclass[pre,reprint,superscriptaddress,amsmath,amssymb,floatfix,nofootinbib]{revtex4-2}
\usepackage{graphicx,booktabs,xcolor,enumitem}
\usepackage[hidelinks]{hyperref}
\usepackage{url}
\newif\ifarxiv\arxivfalse 
\begin{document}

\title{Closed-form transport cross sections from partial Rutherford scattering and their molecular-dynamics test in the one-component plasma}

\author{Jawon Jo}
\email{jawon21c@postech.ac.kr}
\affiliation{Pohang University of Science and Technology (POSTECH), 77 Cheongam-ro, Nam-gu, Pohang-si, Gyeongsangbuk-do 37673, Republic of Korea}
\author{Min Uk Lee}
\email{min***@mju.ac.kr}
\affiliation{Division of Semiconductor Engineering, Myongji University, Yongin-si, Gyeonggi-do 17058, Republic of Korea}
\author{Jeong-Young Ji}
\email{j.y***@snu.ac.kr}
\affiliation{Seoul National University, 1 Gwanak-ro, Gwanak-gu, Seoul 08826, Republic of Korea}
\affiliation{Utah State University, Old Main Hill, Logan, Utah 84322, USA}

\date{\today}

\begin{abstract}
The usual cutoffs at small and large impact parameters fix the Coulomb logarithm of plasma transport theory only up to an additive constant. We derive transport cross sections from partial Rutherford scattering: two particles follow the unscreened Coulomb orbit only while their separation is smaller than a distance $r_c$, and the rest of the trajectory is treated as a screened, small-angle deflection. The inner parts of the momentum- and stress-transfer cross sections follow in closed form, and the far field outside $r_c$ adds a term that depends only on the ratio of $r_c$ to the Debye length. At weak coupling the resulting Coulomb logarithm does not depend on $r_c$ and reduces to the known result for the Debye potential, including the constant. We test the model with molecular-dynamics (MD) simulations of the one-component plasma. With $r_c$ equal to the Wigner--Seitz radius and no fitted parameter, the model overestimates the self-diffusion coefficient $D$ by 5--9\% for coupling parameters $0.01\le\Gamma\le3.2$. In MD, $D$ and the kinetic shear viscosity $\eta_{kk}$ require effective Coulomb logarithms that differ by 10--24\%, which no single logarithm provides. The model obtains both from one scattering angle. At the four values of $\Gamma$ between 0.05 and 0.8 at which both were measured, its ratio $\eta_{kk}/(\rho D)$, where $\rho$ is the mass density, agrees with MD to within 1.5\% and lies well below the Landau value. The remaining error is thus common to $D$ and $\eta_{kk}$, as expected if the logarithm is too small overall. At weak coupling dynamic screening explains this error: when the Lenard--Balescu correction is added to the outer part, $D$ agrees with MD to within 1\% at three values of $\Gamma$ between 0.02 and 0.05. The closed forms can be used directly in Monte Carlo collision and hydrodynamic models of moderately coupled plasmas.
\end{abstract}

\maketitle

\section{Introduction}

Collisional transport in a plasma is governed by Coulomb collisions~\cite{Landau1936,Spitzer1962,Braginskii1965}. Because the Coulomb force has no intrinsic range, the cross section for momentum transfer diverges logarithmically at large impact parameters $b$. The integral over $b$ is therefore cut off at $b_{\max}\approx\lambda_D$, the Debye length, beyond which the other particles screen the interaction. If the deflection is also approximated by its small-angle form, as in Landau's original derivation~\cite{Landau1936}, the integral diverges at small $b$ as well, and a second cutoff is introduced at $b_{\min}\approx b_0=q^2/(m_{ab}u^2)$, the impact parameter for $90^\circ$ Rutherford scattering of two charges $q$ with reduced mass $m_{ab}$ and relative speed $u$~\cite{Landau1936,Spitzer1962}. (We use Gaussian units and measure temperature in energy units.) With the full Rutherford orbit no lower cutoff is needed. In both cases the Coulomb logarithm $\ln\Lambda=\ln(\lambda_D/b_0)$ is obtained to logarithmic accuracy, that is, up to an additive constant of order unity. The cutoffs leave this constant undetermined: replacing $b_{\max}=\lambda_D$ by $2\lambda_D$, for example, changes the logarithm by $\ln2$.

The constant is not negligible even at weak coupling, because its share decreases only as $1/\ln\Lambda$. We measure the coupling by $\Gamma=q^{2}/(aT)$, where $a=(3/4\pi n)^{1/3}$ is the Wigner--Seitz radius. For ions with static Debye screening the constant lowers $\ln\Lambda$ by $13\%$ at $\Gamma=0.001$ and by $27\%$ at $\Gamma=0.05$ (Sec.~\ref{sec:far}). It matters most where $\ln\Lambda$ is only a few, as in inertial-confinement-fusion (ICF) plasmas~\cite{BPS2005,Angus2025} and in ultracold neutral plasmas~\cite{Killian2007}, and there the transport of ions has observable consequences. In simulations of an ICF implosion, ion viscosity changed the ion temperature at shock convergence and the volume of the mixed fuel--shell layer~\cite{Vold2015}. In ultracold neutral plasmas the velocity relaxation and the self-diffusion of ions have been measured directly~\cite{Bannasch2012,Strickler2016}. The available transport models still differ: in a code comparison most coefficients varied by about $20\%$ at best even for weakly coupled plasmas~\cite{Grabowski2020}.

Several theories remove the cutoffs systematically. The convergent kinetic theories of Gould and DeWitt and of Brown, Preston, and Singleton expand in the coupling strength. By combining the Boltzmann and Lenard--Balescu operators they obtain the logarithm together with its additive constant without cutoffs~\cite{GouldDeWitt1967,BPS2005}: the Debye length enters through the dielectric response of the plasma and $b_0$ through the exact Coulomb scattering. The effective-potential theory (EPT) of Baalrud and Daligault extends the binary-collision picture to moderate coupling by replacing the bare interaction with the potential of mean force~\cite{BaalrudDaligault2013}. Monte Carlo collision methods for particle simulations have been extended from weakly to moderately coupled plasmas by combining cumulative small-angle and single large-angle scattering~\cite{Angus2025}. On the simulation side, molecular dynamics (MD) of electron--ion temperature equilibration agrees with the theory of Ref.~\cite{BPS2005} within the simulation errors when the Coulomb logarithm exceeds about one~\cite{Glosli2008}, and MD of the one-component plasma (OCP) has provided transport coefficients over a wide range of coupling~\cite{Daligault2012,DRB2014}.

For static Debye screening, Liboff~\cite{Liboff1959} obtained the constant by introducing an intermediate length $L$ satisfying $b_0\ll L\ll\lambda_D$. The interaction is treated as unscreened within a sphere of radius $L$ and screened outside it. To evaluate the cross sections, Liboff split the impact-parameter integral at $L$ and used the complete unscreened Rutherford orbit for $b<L$, an approximation valid when $b_0\ll L$. The logarithm is independent of $L$.

\begin{figure}[t]\centering
\includegraphics[width=0.86\columnwidth]{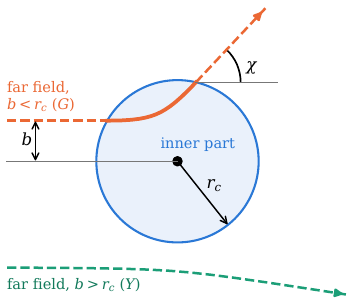}
\caption{Geometry of the model. Inside the sphere of radius $r_c$ the relative orbit is the unscreened Coulomb orbit (solid, drawn for $r_c=3b_0$ and $b=0.5\,r_c$). Outside the sphere the inner part uses straight lines (dashed), and $\chi$ is the resulting deflection angle. The far field adds the small-angle deflection by the screened force along the outer segments of collisions with $b<r_c$ (function $G$ of Sec.~\ref{sec:far}) and along trajectories with $b>r_c$ (function $Y$ of Sec.~\ref{sec:far}; lower curve, a sketch with the bend exaggerated).}\label{fig:geom}
\end{figure}

Here we keep the binary-collision description and the bare Coulomb interaction, and we carry Liboff's picture through for a sphere of arbitrary radius $r_c$ (Fig.~\ref{fig:geom}). The orbit that is Coulombic only inside the sphere is called \emph{partial Rutherford scattering}; it is solved without approximation and gives the \emph{inner part} of the cross sections. The deflection that the same pair acquires outside the sphere, through the screened force, is the \emph{far field}, which we treat in the small-angle approximation. The sum of these two contributions is the \emph{hybrid model}. Its cross sections $\sigma^{(1)}$ and $\sigma^{(2)}$, which enter diffusion and viscosity, are in closed form apart from one function of $r_c/\lambda_D$ that is evaluated numerically once. Three properties make this construction useful:
\begin{enumerate}[label=(\roman*)]
\item At weak coupling the Coulomb logarithm of the hybrid model is independent of $r_c$, because the inner part contributes $\ln(r_c/b_0)$ and the far field contributes $\ln(\lambda_D/r_c)$. It equals Liboff's result for the Debye potential, including the constant.
\item At moderate coupling the result depends on $r_c$. Any length set by the total density satisfies label invariance: dividing the particles into two labeled but identical species does not change any prediction. Of the two such lengths that we compare, $r_c=a$ gives the smaller deviation from MD.
\item Because $\sigma^{(1)}$ and $\sigma^{(2)}$ come from the same scattering angle, the model predicts the self-diffusion coefficient $D$ and the kinetic shear viscosity $\eta_{kk}$ together. A speed-independent factor in the cross sections drops out of the ratio $\eta_{kk}/(\rho D)$, where $\rho=nm$ is the mass density. The ratio therefore tests the combined speed and angle dependence of the cross sections, and the individual coefficients test their size.
\end{enumerate}

We test the model with MD simulations of the OCP for $0.01\le\Gamma\le3.2$. The self-diffusion coefficient $D$ tests $\sigma^{(1)}$, and the kinetic shear viscosity $\eta_{kk}$ tests $\sigma^{(2)}$. For each coefficient we use two independent methods, which check each other where their ranges overlap. We obtain $D$ from the velocity autocorrelation function and, at weak coupling, where that function is expensive to converge, from the relaxation of a relative flow; the latter extends the data to $\Gamma=0.01$. We obtain $\eta_{kk}$ from Green--Kubo integrals and from the relaxation of an imposed temperature anisotropy, which gives the same coefficient directly from a nonequilibrium decay. The two coefficients are compared with the model separately and through their ratio.

The paper is organized as follows. Section~\ref{sec:model} derives the cross sections, the weak-coupling limit, and the transport coefficients. Section~\ref{sec:md} describes the simulations and the measurements. Section~\ref{sec:results} compares the model with MD and with other binary-collision models. Section~\ref{sec:discussion} discusses the remaining error. Appendix~\ref{app:chi} derives the scattering angle, Appendix~\ref{app:flow} gives the corrections to the flow-relaxation data, Appendix~\ref{app:lr} the linear-response relation used for the anisotropy relaxation, and Appendix~\ref{app:lb} the calculation of dynamic screening.

\section{Model}\label{sec:model}

\subsection{Partial Rutherford scattering}

Consider two particles of charges $q_a,q_b$ and reduced mass $m_{ab}$ that approach with relative speed $u$ and impact parameter $b$. The $90^\circ$ impact parameter of Rutherford scattering is
\begin{equation}
b_0=\frac{q_aq_b}{m_{ab}u^2},
\end{equation}
and we define the ratio $\ell=r_c/b_0$. The particles move on straight lines while their separation exceeds $r_c$, and they follow the unscreened Coulomb orbit while their separation is smaller than $r_c$. Solving the orbit inside the sphere and matching it to straight lines at $r=r_c$ gives the deflection angle $\chi$ in closed form (Appendix~\ref{app:chi}):
\begin{equation}
\cot\frac{\chi}{2}=\frac{(1+\ell)\,\hat b}{\sqrt{1-\hat b^{2}}},\qquad \hat b=\frac{b}{r_c}\le1 .
\label{eq:chi}
\end{equation}
A grazing trajectory ($\hat b\to1$) is not deflected, and a head-on one ($\hat b\to0$) is reflected. For $\ell\gg1$ and $b\ll r_c$, Eq.~\eqref{eq:chi} reduces to Rutherford's $\tan(\chi/2)=b_0/b$.

\subsection{Closed-form inner cross sections}

The transport cross sections are
\begin{equation}
\sigma^{(l)}(u)=2\pi\int_0^{\infty}\left[1-\cos^{l}\chi(b)\right]b\,db,\qquad l=1,2 .
\end{equation}
The deflection of Eq.~\eqref{eq:chi} vanishes for $b\ge r_c$, so the inner parts of these integrals extend only to $b=r_c$. With $x=\hat b^{2}$, Eq.~\eqref{eq:chi} gives
\begin{equation}
\begin{gathered}
\sin^{2}\frac{\chi}{2}=\frac{1-x}{1+Ax},\\ \cos^{2}\frac{\chi}{2}=\frac{(1+A)x}{1+Ax},\\ A=\ell(\ell+2).
\end{gathered}
\end{equation}
Both integrals are then elementary:
\begin{align}
\sigma^{(1)}_{\rm in}&=\pi r_c^{2}\int_0^1\frac{2(1-x)}{1+Ax}\,dx=2\pi r_c^{2}F_1(A),\nonumber\\
F_1(A)&=\frac{(1+A)\ln(1+A)-A}{A^{2}},\label{eq:F1}\\
\sigma^{(2)}_{\rm in}&=\pi r_c^{2}\int_0^1\frac{4(1+A)x(1-x)}{(1+Ax)^{2}}\,dx=\pi r_c^{2}F_2(A),\nonumber\\
F_2(A)&=\frac{4(1+A)\left[(2+A)\ln(1+A)-2A\right]}{A^{3}}.\label{eq:F2}
\end{align}
For fast collisions ($\ell\gg1$),
\begin{equation}
\sigma^{(1)}_{\rm in}\simeq2\pi b_0^{2}\left[\ln\ell^{2}-1\right],\qquad
\sigma^{(2)}_{\rm in}\simeq2\sigma^{(1)}_{\rm in}-4\pi b_0^{2}.
\label{eq:fast}
\end{equation}
For comparison, the complete Rutherford orbit cut off at $b_{\max}$ gives $\sigma^{(1)}=2\pi b_0^{2}\ln(1+b_{\max}^{2}/b_0^{2})$, which is $2\pi b_0^{2}\ln(b_{\max}^{2}/b_0^{2})$ for $b_{\max}\gg b_0$. The first of Eqs.~\eqref{eq:fast} equals this cross section with $b_{\max}=e^{-1/2}r_c$. For slow collisions ($\ell\ll1$) the cross sections saturate at the hard-sphere values $\pi r_c^{2}$ and $\tfrac23\pi r_c^{2}$, instead of diverging as $u^{-4}$.

\subsection{Far field and hybrid cross sections}\label{sec:far}

The inner part ignores the force that the two particles exert on each other while their separation exceeds $r_c$. There we take the force of the Debye-screened potential $\phi(r)=q_aq_b\,e^{-r/\lambda_D}/r$. It acts between the same two particles; the other particles enter only through the screening. We call the deflection that it produces the far field and treat it in the small-angle approximation.

\paragraph{Deflections.} A particle that moves with speed $u$ on a straight line at distance $b$ from the center is deflected by the transverse impulse of the screened force through the small angle
\begin{equation}
\theta=b_0\,b\int\frac{(1+r/\lambda_D)\,e^{-r/\lambda_D}}{r^{3}}\,ds,\qquad r=\sqrt{b^{2}+s^{2}},
\label{eq:impulse}
\end{equation}
where $s$ is the coordinate along the line. Two kinds of trajectory contribute (Fig.~\ref{fig:geom}). A trajectory with $b>r_c$ never enters the sphere, and Eq.~\eqref{eq:impulse}, integrated over the whole line, gives $\theta_{\rm far}=(2b_0/\lambda_D)K_1(b/\lambda_D)$, where $K_\nu$ is the modified Bessel function. A trajectory with $b<r_c$ has two outer segments, one before and one after the Coulomb orbit. Each lies on a straight line at distance $b$ from the center, and together they add $\theta_{\rm out}=(2b_0/b)P(\hat b,y_c)$ to the inner deflection $\chi$ of Eq.~\eqref{eq:chi}. Here $y_c=r_c/\lambda_D$ and
\begin{equation}
\begin{gathered}
P(\hat b,y_c)=\hat b^{2}\int_{\sqrt{1-\hat b^{2}}}^{\infty}\frac{(1+y_cr)\,e^{-y_cr}}{r^{3}}\,ds,\\ r=\sqrt{\hat b^{2}+s^{2}}
\end{gathered}
\end{equation}
(lengths in units of $r_c$).

\paragraph{Cross sections.} For small deflections, $1-\cos\chi\simeq\chi^{2}/2$ and $1-\cos^{2}\chi\simeq\chi^{2}$. The trajectories with $b>r_c$ then contribute $2\pi b_0^{2}\cdot2Y(y_c)$ to $\sigma^{(1)}$, with
\begin{equation}
2Y(y)=2\int_y^\infty tK_1(t)^{2}\,dt=y^{2}\left[K_0(y)K_2(y)-K_1(y)^{2}\right].
\end{equation}
For $b<r_c$ the outer segments change $1-\cos\chi$ by $\chi\,\theta_{\rm out}+\theta_{\rm out}^{2}/2$ to second order in the deflections. In the cross term we use the small-angle form of Eq.~\eqref{eq:chi}, $\chi\simeq(2b_0/b)\sqrt{1-\hat b^{2}}$. The integral over $b<r_c$ then gives $2\pi b_0^{2}\,G(y_c)$, with
\begin{equation}
G(y_c)=2\int_0^1\frac{d\hat b}{\hat b}\left[2\sqrt{1-\hat b^{2}}\,P+P^{2}\right].
\end{equation}
Adding these terms to the inner part gives the hybrid cross sections
\begin{align}
\sigma^{(1)}_{\rm hyb}&=2\pi r_c^{2}F_1(A)+2\pi b_0^{2}\left[G(y_c)+2Y(y_c)\right],\label{eq:hyb1}\\
\sigma^{(2)}_{\rm hyb}&=\pi r_c^{2}F_2(A)+4\pi b_0^{2}\left[G(y_c)+2Y(y_c)\right].\label{eq:hyb2}
\end{align}
The factor of two in the second line comes from $1-\cos^{2}\chi\simeq2(1-\cos\chi)$ at small angles.

\begin{figure}[t]\centering
\includegraphics[width=0.9\columnwidth]{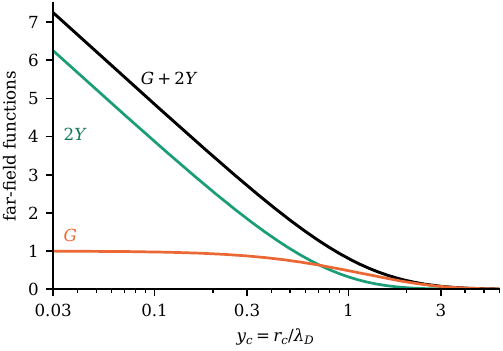}
\caption{The far-field functions $G(y_c)$ (outer segments of collisions with $b<r_c$) and $2Y(y_c)$ (collisions with $b>r_c$), and their sum, which enters Eqs.~\eqref{eq:hyb1} and \eqref{eq:hyb2}.}\label{fig:far}
\end{figure}

Figure~\ref{fig:far} shows the two functions. For $y\to0$, $2Y\to\ln(4/y^{2})-2\gamma_E-1$, where $\gamma_E$ is Euler's constant, and for $y\gg1$, $2Y\simeq(\pi/2)e^{-2y}$. Without screening $G(0)=1$, so the outer segments, including the cross term, contribute $2\pi b_0^{2}$ and remove the $-1$ in Eq.~\eqref{eq:fast}. $G$ depends on $y_c$ alone and needs to be integrated numerically only once; a table is provided with the data of this article.

\paragraph{Range of the small-angle forms.} The expressions for the far field are derived for fast collisions, $b_0\ll r_c$. A measure of the deflections involved is the small-angle deflection at $b=r_c$, $\theta_c\equiv\theta_{\rm far}(r_c)=(2b_0/r_c)\,y_cK_1(y_c)$. For slow collisions, in particular those with $\theta_c>1$~rad, the same expressions are used outside the conditions of their derivation. We take the closed forms \eqref{eq:hyb1} and \eqref{eq:hyb2} as the definition of the model at all speeds, and we judge them by the comparison with MD in Sec.~\ref{sec:results}.

\paragraph{Weak-coupling limit.} At weak coupling thermal collisions have $b_0\ll r_c\ll\lambda_D$. Then $\sigma^{(1)}_{\rm in}\to2\pi b_0^{2}(\ln\ell^{2}-1)$, $G\to1$, and $2Y\to\ln(4\lambda_D^{2}/r_c^{2})-2\gamma_E-1$, so
\begin{equation}
\sigma^{(1)}_{\rm hyb}\simeq4\pi b_0^{2}\left[\ln\frac{2\lambda_D}{b_0}-\gamma_E-\frac12\right].
\end{equation}
The radius $r_c$ has dropped out. The same expansion for the stress-transfer cross section gives $\sigma^{(2)}_{\rm hyb}\simeq8\pi b_0^{2}[\ln(2\lambda_D/b_0)-\gamma_E-1]$. These are the results of Liboff for the Debye potential [Eqs.~(4.21) and (4.14) of Ref.~\cite{Liboff1959}].

The effective Coulomb logarithm of the collision integral $\Omega^{(1,1)}$ is the average over a Maxwellian distribution of relative speeds,
\begin{equation}
\bar L\equiv\int_0^\infty 2\hat u\,e^{-\hat u^{2}}\,\frac{\sigma^{(1)}(\hat u)}{4\pi b_0^{2}(\hat u)}\,d\hat u,\qquad\hat u=u\sqrt{\frac{m_{ab}}{2T}} .
\label{eq:Lbar}
\end{equation}
For the OCP at weak coupling it becomes
\begin{equation}
\bar L_{\rm hyb}\simeq\frac12\ln\frac{16}{3\Gamma^{3}}-2\gamma_E-\frac12=-\frac32\ln\Gamma-0.817,
\label{eq:Lhyb}
\end{equation}
which equals Eq.~(4.28) of Ref.~\cite{Liboff1959}. If $b_0$ in $\Lambda=\lambda_D/b_0$ is evaluated at the mean-square relative speed, $m_{ab}\langle u^{2}\rangle=3T$, so that $b_0=q^{2}/(3T)$, then $\bar L_{\rm hyb}=\ln\Lambda-1.367$. Equation~\eqref{eq:Lhyb} agrees with the full hybrid logarithm to within $1\%$ for $\Gamma\le0.05$. The hybrid model therefore has the weak-coupling limit of the Debye potential, including the constant, without any adjustable parameter.

\begin{figure*}[t]\centering
\includegraphics[width=\textwidth]{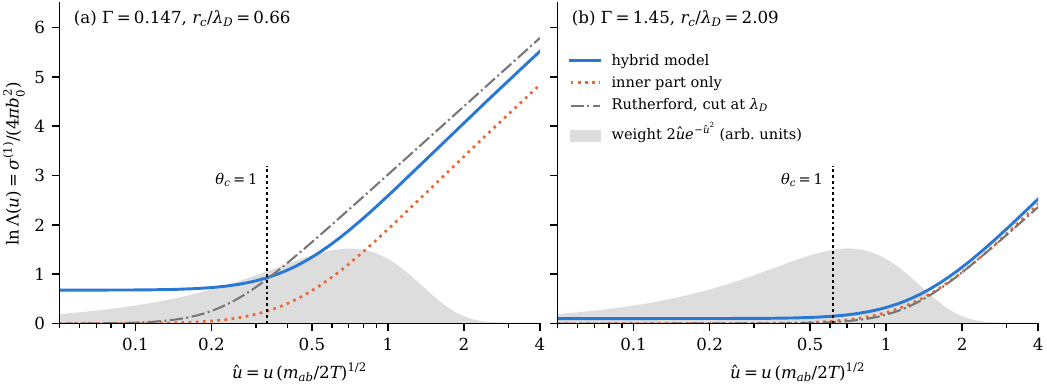}
\caption{Speed-dependent Coulomb logarithm $\ln\Lambda(u)=\sigma^{(1)}(u)/(4\pi b_0^{2})$ for the OCP with $r_c=a$ at (a) $\Gamma=0.147$ and (b) $\Gamma=1.45$. Solid: hybrid model, Eq.~\eqref{eq:hyb1}. Dotted: inner part only, Eq.~\eqref{eq:F1}. Dash-dotted: Rutherford cross section cut at $\lambda_D$, $\tfrac12\ln(1+\lambda_D^{2}/b_0^{2})$. Shaded: weight with which $\ln\Lambda(u)$ enters $\Omega^{(1,1)}$. To the left of the vertical dashed line, $\theta_c>1$~rad, and the small-angle forms of the far field are used outside the conditions of their derivation (see text).}\label{fig:sigma}
\end{figure*}

\paragraph{Speed-dependent logarithm.} The model replaces the constant Coulomb logarithm by one that depends on the relative speed, $\ln\Lambda(u)\equiv\sigma^{(1)}_{\rm hyb}(u)/(4\pi b_0^{2})$ (Fig.~\ref{fig:sigma}). Three features of this function determine the results below. (i) For fast collisions the hybrid curve lies parallel to the Rutherford curve cut at $\lambda_D$. At weak coupling the offset between them is $\ln2-\gamma_E-\tfrac12=-0.38$, which is the additive constant discussed in the Introduction. (ii) For slow collisions the inner cross section saturates at the hard-sphere value, so its contribution to $\ln\Lambda(u)$ vanishes as $u^{4}$, and the hybrid curve approaches the constant $\tfrac12[G(y_c)+2Y(y_c)]$ of the far field. The far field therefore matters most for slow collisions; it contributes about $30\%$ of the collision integral $\Omega^{(1,1)}$ (defined in Sec.~\ref{sec:ce}) at every $\Gamma\le3$. (iii) Because the logarithm grows with the relative speed, a coefficient that weights fast collisions more strongly has a larger effective logarithm. This is one of the reasons why $\eta_{kk}/(\rho D)$ departs from its Landau value (Sec.~\ref{sec:ce}).

\subsection{Choice of $r_c$}\label{sec:rc}

At moderate coupling the result depends on $r_c$, which must therefore be chosen on physical grounds. One requirement is \emph{label invariance}: dividing a one-component plasma into two labeled but identical species must not change any physical prediction. Our flow-relaxation measurement uses exactly such a division (Sec.~\ref{sec:Dmd}). A cutoff set by the density $n_b$ of the partner species, such as $n_b^{-1/3}$, violates the requirement: each labeled half has the density $n/2$, so the cross sections would change with the labeling. Any length set by the total density satisfies it.

We compare two natural lengths of this kind, the Wigner--Seitz radius $a$ and the mean spacing $n^{-1/3}=1.61\,a$. Label invariance does not decide between them. We take $r_c=a$ because it gives the smaller and more uniform deviation from MD: for $\Gamma\le1.6$ the ratio $D_{\rm MD}/D_{\rm model}$ of Table~\ref{tab:D} lies between $0.92$ and $0.94$ with $r_c=a$, and rises from $0.94$ to $1.19$ with $r_c=n^{-1/3}$. The MD data were thus used once, to choose between two predefined lengths; $r_c$ was not fitted.

\subsection{Transport coefficients}\label{sec:ce}

This subsection collects the formulas that turn the cross sections into the two measured coefficients, $D$ and $\eta_{kk}$, and into their ratio. Given the cross sections, the transport coefficients follow from the Chapman--Enskog (CE) solution of the Boltzmann equation~\cite{ChapmanCowling,HCB1954}. The collision integrals are
\begin{equation}
\Omega^{(l,s)}=\sqrt{\frac{T}{2\pi m_{ab}}}\int_0^\infty e^{-\hat u^{2}}\hat u^{2s+3}\sigma^{(l)}(\hat u)\,d\hat u,
\end{equation}
and the first CE approximations are
\begin{equation}
[D]_1=\frac{3T}{8nm\,\Omega^{(1,1)}},\qquad[\eta]_1=\frac{5T}{8\,\Omega^{(2,2)}}.
\end{equation}
We use the second approximation (two Sonine polynomials), which multiplies these by the factors
\begin{equation}
\begin{gathered}
f_D=\left[1-\frac{(6C^*-5)^{2}}{55-12B^*+16A^*}\right]^{-1},\\ f_\eta=1+\frac{b_{12}^{2}}{b_{11}b_{22}-b_{12}^{2}},
\end{gathered}
\end{equation}
with
\begin{equation}
\begin{gathered}
b_{11}=4\Omega^{(2,2)},\\ b_{12}=7\Omega^{(2,2)}-2\Omega^{(2,3)},\\ b_{22}=\tfrac{301}{12}\Omega^{(2,2)}-7\Omega^{(2,3)}+\Omega^{(2,4)}.
\end{gathered}
\end{equation}
Here $A^*,B^*,C^*$ are the usual ratios of collision integrals~\cite{ChapmanCowling,HCB1954}; the formulas are given in Secs.~9.6 and 9.7 and Eq.~(10.6,\,5) of Ref.~\cite{ChapmanCowling}. For a speed-independent Coulomb logarithm (the Landau limit) they give $f_D=1.180$ and $f_\eta=1.152$. The converged values, which we obtained from the Landau collision operator with up to six Sonine polynomials, are $f_D=1.190$ and $f_\eta=1.158$. For the hybrid cross sections the factors are closer to one: $f_D=1.12$ and $f_\eta=1.11$ at $\Gamma=0.05$, and $1.02$ and $1.01$ at $\Gamma=3$.

We checked that higher approximations are not needed. We solved the linearized Boltzmann equation for the hybrid cross sections with up to eight Sonine polynomials for $D$ and six for $\eta$, using the full angular dependence of the inner part and the small-angle limit for the far field. The converged $D$ exceeds the second approximation by $0.4\%$ at $\Gamma=0.01$, by $0.3\%$ at $\Gamma=0.05$, and by less than $0.1\%$ for $\Gamma\ge0.27$. The ratio $\eta/(\rho D)$ changes by at most $0.001$ for all $\Gamma$ considered.

\paragraph{The ratio $\eta/(\rho D)$.} In a binary-collision theory the viscosity is the kinetic one, $\eta=\eta_{kk}$ (Sec.~\ref{sec:gk}). In the first approximation,
\begin{equation}
\frac{\eta}{\rho D}=\frac{5}{6A^*},\qquad A^*=\frac{\Omega^{(2,2)}}{2\Omega^{(1,1)}}.
\end{equation}
In the Landau limit $\sigma^{(2)}=2\sigma^{(1)}$ with a speed-independent logarithm, so $A^*=1$ and $\eta/(\rho D)=\tfrac56f_\eta/f_D$. This is $5/6$ in the first approximation, $0.813$ in the second, and $0.811$ converged, independent of the value of the Coulomb logarithm. At finite coupling the ratio departs from this value for three reasons, all of which the hybrid cross sections contain:
\begin{enumerate}[label=(\alph*)]
\item the logarithm grows with relative speed (Fig.~\ref{fig:sigma}), and $\Omega^{(2,2)}$ weights faster collisions than $\Omega^{(1,1)}$, which makes $A^*>1$;
\item at large angles $\sigma^{(2)}/\sigma^{(1)}$ falls below 2, which reduces $A^*$;
\item the stress moment couples to higher Sonine moments, which enters through $f_\eta$ and $f_D$.
\end{enumerate}
We do not separate the three contributions here. The model is constructed for, and tested on, transport coefficients, which are moments of the collision operator. We make no claim about the full angular distribution of deflections, for which composite small-angle/large-angle schemes are known to differ from the Boltzmann result~\cite{Zhang2026}.

\section{Molecular dynamics}\label{sec:md}

\subsection{System, code, and units}
We simulate the OCP: $N$ point ions of charge $q$ and mass $m$ in a cubic periodic box with a uniform neutralizing background. The simulations use CCMD (Coulomb-collision molecular dynamics), a GPU code for Coulomb and screened-Coulomb plasmas, which is a successor of the code used in Ref.~\cite{Jo2025}. We used versions 30--81~\cite{CCMD}; the version of each set of simulations is listed with the data. The force calculation, the integrator, and the diagnostics used here are the same in all these versions up to round-off. Long-range forces are computed with the fast multipole method (FMM) for $N=10^{5}$ (relative rms force error $6\times10^{-7}$ at $\Gamma=0.16$ and $3.5\times10^{-6}$ at $\Gamma=16$, measured against an Ewald sum with tolerance $10^{-12}$) and with Ewald summation for $N\le40960$, both including all periodic images. We use the reduced coefficients
\begin{equation}
D^*=\frac{D}{a^{2}\omega_p},\qquad\eta^*=\frac{\eta}{nm\,\omega_pa^{2}},\qquad\omega_p^{2}=\frac{4\pi nq^{2}}{m}.
\end{equation}
All reduced quantities use the kinetic temperature measured in the simulation rather than the thermostat target.

Each simulation starts from random positions and is equilibrated with a velocity-rescaling or Langevin thermostat for at least 10 plasma periods, and is then run in the microcanonical ensemble. The energy drift stays below $10^{-4}$ of the total kinetic energy in all production simulations except the flow-relaxation set at $\Gamma=0.010$ (Appendix~\ref{app:flow}). The random initial positions leave a weak plasma oscillation at the longest wavelengths of the box, which a global thermostat does not remove. In our largest boxes it causes a kinetic anisotropy of order $10^{-3}$ that persists during production. This residual anisotropy vanishes in the pair mean of the anisotropy measurement (Sec.~\ref{sec:p5e}), is undetectable within the uncertainty of the Green--Kubo results, and contributes less than $10^{-3}$ to the velocity autocorrelation integral.

\paragraph{Soft core.} At separations below $r_{\min}$ the force is held constant at its value at $r_{\min}$, which regularizes close encounters. In all simulations with $\Gamma>0.035$ this changes $\Omega^{(1,1)}$ by less than $0.02\%$. For the three weakest couplings we correct $D$ for it (Appendix~\ref{app:flow}).

\subsection{Self-diffusion}\label{sec:Dmd}
\paragraph{Velocity autocorrelation.} The self-diffusion coefficient is obtained from the velocity autocorrelation function (VACF) $Z(t)$,
\begin{equation}
\label{eq:vacf}
D=\frac{T}{m}\int_0^\infty Z(t)\,dt,\qquad Z(t)=\frac{\langle\mathbf v_i(t)\cdot\mathbf v_i(0)\rangle}{\langle v_i^{2}\rangle},
\end{equation}
averaged over all particles and time origins. We use two sets of simulations: $N=10^{5}$ (four per state point; statistical error $0.1$--$0.3\%$) for $0.05\le\Gamma\le16$, and the equilibrium simulations of Sec.~\ref{sec:gk} ($N\le10^{4}$), run for the Green--Kubo viscosity, in which the VACF was recorded as well. In the first set the correlation window at weak coupling ends before $Z$ has decayed completely. For $\Gamma\le0.5$ we therefore integrate until $|Z|<0.02$ and continue with an exponential tail; for larger $\Gamma$ we integrate over the whole window. The tail contributes $1.2$--$1.3\%$ for $\Gamma\le0.16$, which we take as the systematic error.

Changing $N$ from $10^{5}$ to $10^{4}$ changes $D$ by $-0.1\pm0.3\%$, $0.4\pm0.3\%$, and $1.0\pm0.8\%$ at $\Gamma=0.16$, $0.48$, and $1.6$, respectively. At $\Gamma=1.6$, halving the time step changes $D$ by $-0.3\pm0.2\%$ (three pairs of simulations with the same initial states; a fourth pair was excluded because the energy of the simulation with the larger step jumped by $0.8\%$ of the kinetic energy). At weak coupling the time step was tested for the anisotropy relaxation (Sec.~\ref{sec:p5e}), and its effect on the flow relaxation was calculated (Appendix~\ref{app:flow}). We do not extrapolate to infinite system size.

\paragraph{Flow relaxation.} For identical species, linear response requires that a small relative flow between two labeled halves of the plasma decays as $Z(t)$. We use this to extend the data to $\Gamma=0.01$. These simulations have $N=40960$, 64--128 independent initial states per state point, and an initial relative flow $\Delta V(0)=0.40\sqrt{T/m}$. Let $\Delta\hat V(t)=\Delta V(t)/\Delta V(0)$ denote the mean relative flow normalized to its initial value. We integrate $\Delta\hat V$ to the end of the record, where $\ln\Delta\hat V$ has fallen to between $-0.7$ and $-1.1$, and continue it with an exponential fitted to the samples with $\ln\Delta\hat V<-0.3$. The continuation supplies $33$--$50\%$ of the integral, so its error must be controlled. We correct $D$ for three effects, described in Appendix~\ref{app:flow}: the finite initial flow and the heating it causes ($-1.3\%$ to $-1.9\%$), the soft core ($-0.3\%$ to $-1.9\%$, only for $\Gamma\le0.034$) and the time step ($+0.4\%$ at $\Gamma=0.010$), and the slow late decay that the exponential misses ($+1.1\%$ to $+4.4\%$). Only the last one carries a significant systematic error, which is listed in Table~\ref{tab:flow}.
Between $\Gamma=0.08$ and $0.27$, where both methods are available, the ratio $D_{\rm MD}/D_{\rm model}$ from flow relaxation differs by at most $1.2\%$ from that of the VACF, interpolated in $\ln\Gamma$.

\begin{table*}[t]\centering
\caption{Self-diffusion from flow relaxation. $n_s$: number of initial states; $r_{\min}/b_0$ with $b_0=q^{2}/(3T)$; ``late'': correction for the slow late decay (Appendix~\ref{app:flow}). The last column gives MD/model for the hybrid model with $r_c=a$, with the statistical error (bootstrap over the initial states) and the systematic error of the late-decay correction.}\label{tab:flow}
\begin{ruledtabular}
\begin{tabular}{rrrrrl}
$\Gamma$ & $n_s$ & $r_{\min}/b_0$ & late (\%) & $D^*_{\rm MD}$ & MD/model\\
\colrule
0.0101 & 64 & 1.4 & 4.4 & 17610 & $0.930\pm0.008\pm0.003$\\
0.0202 & 128 & 2.4 & 4.1 & 3763 & $0.937\pm0.006\pm0.003$\\
0.0342 & 128 & 1.4 & 3.6 & 1174 & $0.932\pm0.006\pm0.002$\\
0.0805 & 128 & 0.6 & 3.0 & 191.4 & $0.933\pm0.007\pm0.002$\\
0.134 & 128 & 0.4 & 2.0 & 66.7 & $0.918\pm0.006\pm0.001$\\
0.269 & 128 & 0.2 & 1.1 & 18.07 & $0.942\pm0.006\pm0.001$\\
\end{tabular}
\end{ruledtabular}
\end{table*}

\subsection{Green--Kubo viscosity}\label{sec:gk}
The shear viscosity is computed from the stress tensor $\mathsf S=\mathsf K+\mathsf W$, where $K_{\alpha\beta}=\sum_im\,v_{i\alpha}v_{i\beta}$ is the kinetic part and $\mathsf W$ is the virial. The Green--Kubo formula is
\begin{equation}
\begin{gathered}
\eta=\frac{1}{10VT}\int_0^{t_{\rm cut}}\sum_{\alpha\beta}\left\langle S^\circ_{\alpha\beta}(t)S^\circ_{\alpha\beta}(0)\right\rangle dt,\\ \mathsf S^\circ=\mathsf S-\tfrac13\mathbf 1\,{\rm tr}\,\mathsf S .
\end{gathered}
\end{equation}
Here $V$ is the volume of the simulation box. Splitting $\mathsf S=\mathsf K+\mathsf W$ gives $\eta=\eta_{kk}+2\eta_{kp}+\eta_{pp}$. We call $\eta_{kk}$ the kinetic viscosity; it is the only part that a binary-collision kinetic theory predicts. We used $N=10^{4}$ ($4096$ at $\Gamma=0.44$) and 16--32 independent simulations per state point.

The value of the integral depends at the percent level on two choices of the analysis, and this is the level at which we compare with the model. We therefore state the two choices and apply the same rules at every state point. First, we do not subtract the sample mean of the stress. In equilibrium the mean of $\mathsf S^\circ$ vanishes. Subtracting the sample mean of a record of length $t_{\rm run}$ lowers the correlation function by the same amount at all lags, which lowers the integral by about $2\eta\,t_{\rm cut}/t_{\rm run}$ ($0.7$--$4\%$ here). Second, we integrate to $t_{\rm cut}=\max(6\tau_\pi,60/\omega_p)$ and add no exponential tail. Here $\tau_\pi$ is the decay time of the kinetic stress correlation from an exponential fit to its initial decay. For $\Gamma\gtrsim1$ the correlation keeps a small positive tail after it has fallen below $5\%$ of its initial value; an exponential continuation from that point misses it and lowers $\eta_{kk}$ by $3\%$ at $\Gamma=1.45$ and by $7\%$ at $\Gamma=3.2$. Moving the limit between $0.75t_{\rm cut}$ and $1.5t_{\rm cut}$ changes $\eta_{kk}$ by $0.6$--$1.7\%$, which we take as the systematic error. Statistical errors are bootstrap estimates over independent simulations.

\subsection{Kinetic viscosity from anisotropy relaxation}\label{sec:p5e}
Starting from equilibrium positions, we prepare velocities with
\begin{equation}
T_x=\left(1+\tfrac23\delta\right)T,\qquad T_y=T_z=\left(1-\tfrac13\delta\right)T,
\end{equation}
which leaves the mean temperature and the total energy unchanged. We follow the anisotropy of the kinetic stress,
\begin{equation}
\Pi(t)=K_{xx}-\tfrac12\left(K_{yy}+K_{zz}\right),\qquad \hat\Pi(t)=\Pi(t)/\Pi(0).
\end{equation}
This preparation gives $\Pi(0)=NT\delta$ on average. Each initial configuration is used twice, with $+\delta$ and $-\delta$. In the pair mean $\bar\Pi=(\hat\Pi_++\hat\Pi_-)/2$ the corrections to linear response of relative order $\delta$, $\delta^{3}$, \dots\ vanish, together with any anisotropy already present in the initial configuration. The kinetic viscosity is
\begin{equation}
\eta_{kk}=nT\int_0^\infty \bar\Pi(t)\,dt .
\label{eq:etakk}
\end{equation}
This relation is exact in linear response (Appendix~\ref{app:lr}). The perturbation depends only on velocities, so $\bar\Pi(t)$ equals the equilibrium autocorrelation of $\Pi$ divided by its variance. The variance $\langle\Pi^{2}\rangle=3NT^{2}$ is fixed by the Maxwell distribution.

We used $\delta=0.27$, $N=10^{5}$, and 24--48 pairs per state point, and we integrate to the same $t_{\rm cut}$ as in the Green--Kubo analysis. Table~\ref{tab:p5e} compares the two methods. At $\Gamma=1.45$ we also used $\delta=0.135$; the two values differ by $3.5\%\pm3.9\%$, so a dependence on $\delta$ is not resolved. We did not test it at other $\Gamma$.

\begin{table*}[t]\centering
\caption{Kinetic viscosity $\eta^*_{kk}$ from the pair mean of the anisotropy relaxation and from the Green--Kubo integral, both to the same limit $t_{\rm cut}$. The number of pairs is in parentheses.}\label{tab:p5e}
\begin{ruledtabular}
\begin{tabular}{rrlll}
$\Gamma$ & $\delta$ & anisotropy & Green--Kubo & ratio\\
\colrule
0.147 & 0.27 & $38.96\pm0.24$ (48) & $39.20\pm0.50$ & $0.994\pm0.014$\\
0.439 & 0.27 & $5.028\pm0.058$ (24) & $5.020\pm0.047$ & $1.002\pm0.015$\\
1.450 & 0.27 & $0.828\pm0.014$ (24) & $0.803\pm0.010$ & $1.031\pm0.021$\\
1.450 & 0.135 & $0.799\pm0.029$ (24) & $0.803\pm0.010$ & $0.995\pm0.038$\\
\end{tabular}
\end{ruledtabular}
\end{table*}

\paragraph{Weakest coupling.} At $\Gamma=0.048$, where a Green--Kubo calculation would be much more expensive, we rely on the anisotropy relaxation alone. We used 48 pairs from four independent equilibrium simulations, with a time step of $3.3\times10^{-4}/\omega_p$; a step $2.4$ times larger lowered the integral by $0.5\%$ and produced a one-sided energy drift. Eight pairs were followed to $335/\omega_p\approx6\tau_\pi$ and forty to $85/\omega_p$; $\bar\Pi$ is the mean over all pairs up to $85/\omega_p$ and over the long pairs beyond. The integral to the end of the record gives $\eta^*_{kk}=407.0\pm3.2$. Stopping at $0.75t_{\rm cut}$ gives $1.7\%$ less, and an exponential continuation from $85/\omega_p$ gives $2.9\%$ less, because the late decay is again slower than the early one. We take $2\%$ as the systematic error.

\section{Results}\label{sec:results}

\begin{figure}[t]\centering
\includegraphics[width=\columnwidth]{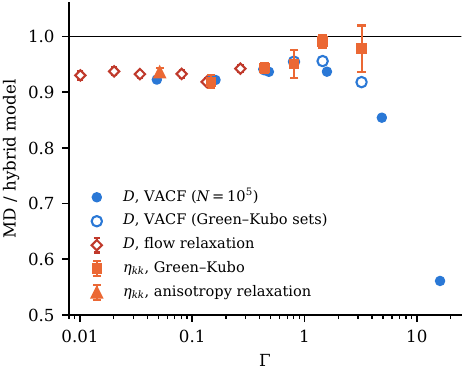}
\caption{Ratio of the MD value to the hybrid-model value ($r_c=a$, second Chapman--Enskog approximation) for the self-diffusion coefficient $D$ and the kinetic shear viscosity $\eta_{kk}$. Error bars are statistical; for flow relaxation they include the systematic error of Table~\ref{tab:flow}. Those of the VACF values are smaller than the symbols. The triangle is shifted to the right by $6\%$ for clarity.}\label{fig:ratio}
\end{figure}

\subsection{Self-diffusion}\label{sec:D}
Figure~\ref{fig:ratio} shows $D_{\rm MD}/D_{\rm model}$, and Table~\ref{tab:D} lists the values from the VACF. Over the whole range $0.01\le\Gamma\le3.2$ the ratio lies between $0.92$ and $0.96$. The model thus overestimates $D$ by $5$--$9\%$, and we see no systematic trend with $\Gamma$. The two sets of VACF simulations, with different $N$ and force method, agree to $2\%$.

The other prescriptions in Table~\ref{tab:D} depend more strongly on $\Gamma$. With $r_c=n^{-1/3}$ the ratio drifts from $0.94$ to $1.19$ over $0.05\le\Gamma\le1.6$. For the Landau formula with $\ln\Lambda=\tfrac12\ln(1+\Lambda^2)$, where $\Lambda=\lambda_D/b_0$ and $b_0=q^{2}/(3T)$, it rises from $1.10$ at $\Gamma=0.01$ to $1.42$ at $\Gamma=0.44$ and falls to $0.76$ at $\Gamma=1.6$. Our $D^*$ agrees with the fit of Ref.~\cite{Daligault2012} to within $2\%$ ($N=10^5$) and $3.3\%$ (Green--Kubo sets) for $\Gamma\ge0.44$. It lies $7$--$8\%$ below the fit at $\Gamma\approx0.15$, where the statistical error of the data behind the fit reaches $5\%$, and $14\%$ below at $\Gamma=0.05$, outside the range $\Gamma\ge0.075$ of those data.

\begin{table*}[t]\centering
\caption{Self-diffusion from the VACF ($N=10^5$). The last four columns give $D^*_{\rm MD}$ divided by the value of each prescription: the hybrid model with $r_c=a$ and with $r_c=n^{-1/3}$, the Landau formula with $\tfrac12\ln(1+\Lambda^2)$ (all in the second approximation), and the fit of Ref.~\cite{Daligault2012}. A dash marks state points at which the Landau logarithm is below $0.01$. For $\Gamma\le0.16$ the exponential tail beyond the end of the correlation window contributes $1.2$--$1.3\%$, which we take as the systematic error.}\label{tab:D}
\begin{ruledtabular}
\begin{tabular}{rrrrrrr}
 & & & \multicolumn{4}{c}{MD divided by}\\\cline{4-7}
$\Gamma$ & $D^*_{\rm MD}$ & $D^*_{\rm hyb}$ & hyb.\ $a$ & hyb.\ $n^{-1/3}$ & Landau & fit~\cite{Daligault2012}\\
\colrule
0.048 & 552.2 & 598.6 & 0.922 & 0.941 & 1.20 & 0.857\\
0.161 & 46.80 & 50.77 & 0.922 & 0.972 & 1.33 & 0.928\\
0.481 & 6.362 & 6.794 & 0.936 & 1.056 & 1.41 & 1.005\\
1.584 & 1.034 & 1.104 & 0.937 & 1.193 & 0.76 & 1.003\\
4.885 & 0.2693 & 0.3153 & 0.854 & 1.297 & --- & 0.981\\
16.12 & 0.0793 & 0.1413 & 0.561 & 1.151 & --- & 0.997\\
\end{tabular}
\end{ruledtabular}
\end{table*}

\subsection{Effective Coulomb logarithm}\label{sec:Leff}

To compare the coefficients on a common footing, we define an effective Coulomb logarithm through the Landau form of each,
\begin{equation}
\begin{gathered}
\ln\Lambda_{\rm eff}^{(D)}\equiv f_D^{\rm L}\sqrt{\frac{\pi}{3}}\,\frac{\Gamma^{-5/2}}{D^*},\\
\ln\Lambda_{\rm eff}^{(\eta)}\equiv \frac56f_\eta^{\rm L}\sqrt{\frac{\pi}{3}}\,\frac{\Gamma^{-5/2}}{\eta^*_{kk}}.
\end{gathered}
\label{eq:Leff}
\end{equation}
We use the converged Landau factors $f_D^{\rm L}=1.190$ and $f_\eta^{\rm L}=1.158$, because the MD coefficients correspond to the converged CE result and not to a finite approximation. If collisions were described by a single, speed-independent logarithm, both definitions would return that logarithm. For the hybrid model $\ln\Lambda_{\rm eff}^{(D)}$ differs from $\bar L$ of Eq.~\eqref{eq:Lbar} by the factor $f_D^{\rm L}/f_D$.

\begin{figure}[t]\centering
\includegraphics[width=\columnwidth]{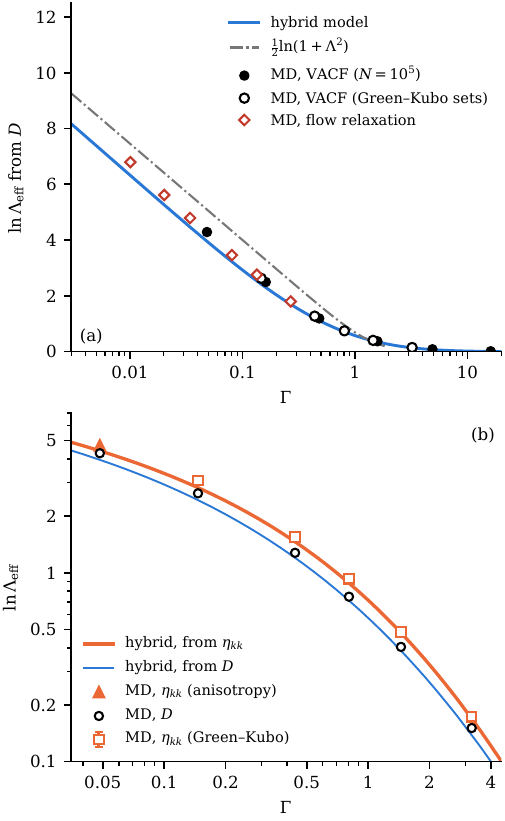}
\caption{Effective Coulomb logarithm, Eq.~\eqref{eq:Leff}. (a) From $D$, for the hybrid model with $r_c=a$, the logarithm $\tfrac12\ln(1+\Lambda^{2})$, and MD. (b) From $\eta_{kk}$ and from $D$. The MD values of $D$ are from the same simulations as $\eta_{kk}$, except at $\Gamma=0.048$, where $D$ is from the VACF.}\label{fig:leff}
\end{figure}

Figure~\ref{fig:leff}(a) shows $\ln\Lambda^{(D)}_{\rm eff}$. The MD value decreases from $6.8$ at $\Gamma=0.01$ to $0.37$ at $\Gamma=1.6$. The logarithm $\tfrac12\ln(1+\Lambda^2)$ lies $0.5$--$0.9$ above it for $\Gamma\le0.5$. The hybrid model lies $4$--$8\%$ below it.

Figure~\ref{fig:leff}(b) compares the logarithms from $D$ and from $\eta_{kk}$. In MD, $\ln\Lambda^{(\eta)}_{\rm eff}$ exceeds $\ln\Lambda^{(D)}_{\rm eff}$ by $10\%$ at $\Gamma=0.048$, by $24\%$ at $\Gamma=0.81$, and by $15\%$ at $\Gamma=3.2$. A single Coulomb logarithm, as in the Landau theory, cannot describe both coefficients. The hybrid model gives two different logarithms from one scattering angle, and up to $\Gamma\approx0.8$ both lie below the MD values by nearly the same fraction.

\subsection{Viscosity}\label{sec:visc}

\begin{table*}[t]\centering
\caption{Viscosity results. $\eta^*_{kk}$: kinetic viscosity; $2\eta^*_{kp}$: kinetic--potential cross term; $\eta^*$: full shear viscosity. The first row is from anisotropy relaxation ($N=10^{5}$, 48 pairs), with $D^*$ from the VACF of Table~\ref{tab:D}; the others are Green--Kubo results with $D^*$ from the same simulations. The last two columns give $\eta_{kk}/(\rho D)$ from MD and from the hybrid model. Errors are statistical; the systematic error of the integration limit is $2\%$ at $\Gamma=0.048$ and at most $1.7\%$ in the other rows.}\label{tab:gk}
\begin{ruledtabular}
\begin{tabular}{rrrrrrrr}
$\Gamma$ & simulations & $\eta^*_{kk}$ & $2\eta^*_{kp}$ & $\eta^*$ & $D^*$ & $\eta_{kk}/(\rho D)$, MD & hybrid\\
\colrule
0.048 & 48 pairs & $407.0\pm3.2$ & --- & --- & 552.2 & $0.737\pm0.006$ & 0.727\\
0.147 & 32 & $39.20\pm0.50$ & $-0.49$ & $38.72\pm0.50$ & 56.36 & $0.696\pm0.009$ & 0.697\\
0.439 & 24 & $5.020\pm0.047$ & $-0.249$ & $4.787\pm0.046$ & 7.503 & $0.669\pm0.006$ & 0.667\\
0.806 & 16 & $1.825\pm0.049$ & $-0.163$ & $1.684\pm0.046$ & 2.797 & $0.652\pm0.018$ & 0.656\\
1.450 & 24 & $0.803\pm0.010$ & $-0.135$ & $0.698\pm0.008$ & 1.188 & $0.676\pm0.008$ & 0.652\\
3.223 & 16 & $0.307\pm0.013$ & $-0.086$ & $0.261\pm0.009$ & 0.434 & $0.707\pm0.030$ & 0.664\\
\end{tabular}
\end{ruledtabular}
\end{table*}

Table~\ref{tab:gk} lists the viscosity results. The Green--Kubo integral and the anisotropy relaxation agree within their errors (Table~\ref{tab:p5e}). The weighted mean of the four ratios is $1.003\pm0.009$; the two entries at $\Gamma=1.45$ share the same Green--Kubo value, so this error is slightly underestimated.

The squares and the triangle in Fig.~\ref{fig:ratio} show $\eta_{kk}$ relative to the model. For $\Gamma\le0.8$ this ratio follows that of $D$: the two differ by $1.4\%$ at $\Gamma=0.048$ and by at most $0.5\%$ at the other three state points. The model thus overestimates $D$ and $\eta_{kk}$ by nearly the same factor. At $\Gamma=1.45$ and $3.2$ the two separate: the model overestimates $D$ by $5\%$ and $9\%$, but $\eta_{kk}$ by only $1\%$ and $2\%$.

The full viscosity $\eta$ also contains the cross term $2\eta_{kp}$, which no binary-collision theory describes. We list it in Table~\ref{tab:gk} for completeness and do not discuss it here.

\subsection{The ratio $\eta_{kk}/(\rho D)$}\label{sec:q}

\begin{figure}[t]\centering
\includegraphics[width=\columnwidth]{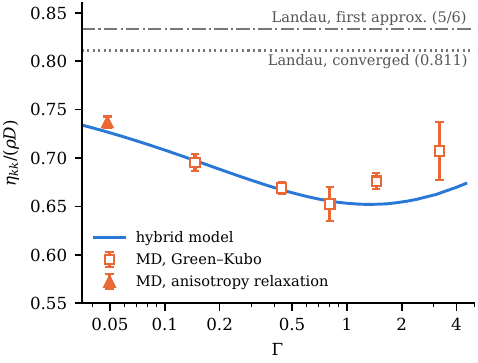}
\caption{Ratio of the kinetic shear viscosity to $\rho D$. Line: hybrid model ($r_c=a$, second Chapman--Enskog approximation). Symbols: MD (Table~\ref{tab:gk}), with statistical errors. Horizontal lines: Landau limit in the first Chapman--Enskog approximation and converged.}\label{fig:etarho}
\end{figure}

Figure~\ref{fig:etarho} shows the ratio in which the overall size of the logarithm does not enter. In MD it decreases from $0.737\pm0.006$ at $\Gamma=0.048$ to $0.652\pm0.018$ at $\Gamma=0.81$ and rises again to $0.707\pm0.030$ at $\Gamma=3.2$. The model follows the decrease. At $\Gamma=0.048$ MD lies $1.4\%$ above the model ($1.8$ standard deviations, and less than the systematic error). At the next three state points the differences are $-0.3\%$, $+0.3\%$, and $-0.5\%$, all within $0.3$ standard deviations. At $\Gamma=1.45$ and $3.2$ MD lies above the model by $3.7\%$ ($3.0$ standard deviations) and $6.6\%$ ($1.5$ standard deviations). The systematic error of the integration limit (at most $1.7\%$) does not remove the excess at $\Gamma=1.45$, but adding it in quadrature lowers the significance to $1.7$ standard deviations. There the anisotropy relaxation with $\delta=0.27$ gives a slightly larger value still.

The converged Landau value $0.811$ lies above the MD ratio by $3.5$ standard deviations at $\Gamma=3.2$ and by more than eight at each of the other state points. For $\Gamma\le0.8$ the measured ratio thus distinguishes a Boltzmann description with a speed-dependent logarithm from the Landau description. It does not by itself select the present cross sections among Boltzmann-type models. For example, a Boltzmann calculation with the Rutherford cross section cut off sharply at $b=\lambda_D$ gives $0.707$ and $0.672$ at $\Gamma=0.15$ and $0.44$, also within $1.4$ standard deviations of MD. Such models are distinguished by $D$.

\subsection{Comparison with other binary-collision models}\label{sec:cmp}

\begin{figure}[t]\centering
\includegraphics[width=\columnwidth]{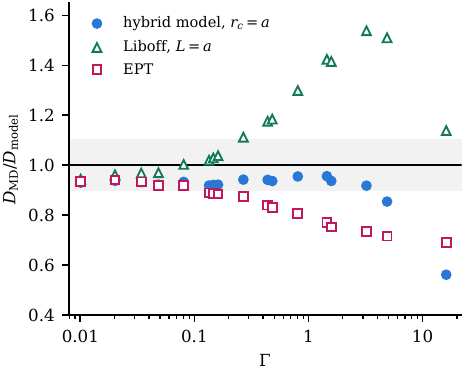}
\caption{$D_{\rm MD}/D_{\rm model}$ for three binary-collision models, all in the second Chapman--Enskog approximation. EPT: effective-potential theory. All MD values of Fig.~\ref{fig:ratio} are used. Shaded band: $\pm10\%$.}\label{fig:models}
\end{figure}

Figure~\ref{fig:models} compares the hybrid model with Liboff's construction, on which it builds, and with EPT, using the same MD data.

\emph{Liboff's construction} with $L=a$ uses the complete unscreened Rutherford orbit for $b<a$ and the same screened small-angle term as the hybrid model for $b>a$. It agrees with MD to within $4\%$ for $0.02\le\Gamma\le0.16$, closer than the hybrid model, but overestimates the collision rate increasingly at stronger coupling (MD/model $1.19$ at $\Gamma=0.48$ and $1.42$ at $\Gamma=1.5$). The reason is that for $L\lesssim b_0$ its inner cross section approaches $2\pi L^{2}$, twice the hard-sphere value $\pi L^{2}$. Ending the Coulomb orbit at $r_c$ removes this excess.

\emph{EPT}~\cite{BaalrudDaligault2013} also keeps a binary-collision structure at moderate coupling, but it replaces the bare Coulomb interaction with the potential of mean force $-T\ln g(r)$ and integrates the orbits numerically. We take the pair distribution $g(r)$ from the hypernetted-chain equation (our implementation). Its $D$ agrees with that of the hybrid model to within $0.5\%$ for $\Gamma\le0.05$. It overestimates $D$ by $19$--$24\%$ at $\Gamma=0.4$--$0.8$ and by $30$--$45\%$ for $1.5\le\Gamma\le16$. This is consistent with the $30$--$40\%$ underestimate of the collision rate reported by its authors, who correct it with a modified Enskog theory~\cite{BaalrudDaligault2015}; we show the uncorrected theory. With that correction EPT is the more accurate binary description at strong coupling, and already at $\Gamma=16$ the uncorrected theory is closer to MD than the hybrid model.

Of the three models, only the hybrid model stays within $10\%$ of MD over the whole range $0.01\le\Gamma\le3.2$.

\subsection{Range of validity}\label{sec:strong}
Above $\Gamma\approx3$ the model departs from MD: it overestimates $D$ by $17\%$ at $\Gamma=4.9$ and by $78\%$ at $\Gamma=16$ (Table~\ref{tab:D}). We therefore limit it to $\Gamma\lesssim3$. This limit is an empirical result of the comparison.

The direction of the departure is expected. For $\Gamma\gg1$ the inner cross sections become those of hard spheres of diameter $r_c$ and the far field vanishes, so the velocity relaxation time grows as $\Gamma^{1/2}/\omega_p$. In MD it stays nearly constant for $3.2\le\Gamma\le16$, as found in Ref.~\cite{Daligault2012}. For $\Gamma>1/3$, moreover, $\lambda_D$ is shorter than $a$. The Debye form of the far field is then an extrapolation, supported only by the agreement with MD. The behavior at stronger coupling will be reported separately.

\section{Discussion}\label{sec:discussion}

\paragraph{A common error in the size of the logarithm.} At the four state points with $0.048\le\Gamma\le0.8$ the ratio $\eta_{kk}/(\rho D)$ is reproduced to within $1.5\%$, while $D$ and $\eta_{kk}$ are each overestimated by $5$--$9\%$. In this range the remaining error is therefore consistent with an effective Coulomb logarithm that is too small by $5$--$8\%$. For $D$ alone the error continues to $\Gamma=0.01$ without a trend.

\paragraph{The error at weak coupling is not specific to the model.} At weak coupling the Coulomb logarithm of the model equals the result for scattering in the Debye potential [Eq.~\eqref{eq:Lhyb}], to within $1\%$ for $\Gamma\le0.05$. The error of $6$--$8\%$ in $D$ there is therefore shared by Boltzmann theory with static Debye screening. It is not a consequence of the finite-distance construction or of the choice of $r_c$. Nor can a different $r_c$ remove the error at moderate coupling: no single $r_c$ gives both coefficients, because a value that reproduces $D$ depends on $\Gamma$ and then misses the ratio $\eta_{kk}/(\rho D)$ by two or more standard deviations.

\begin{figure*}[t]\centering
\includegraphics[width=\textwidth]{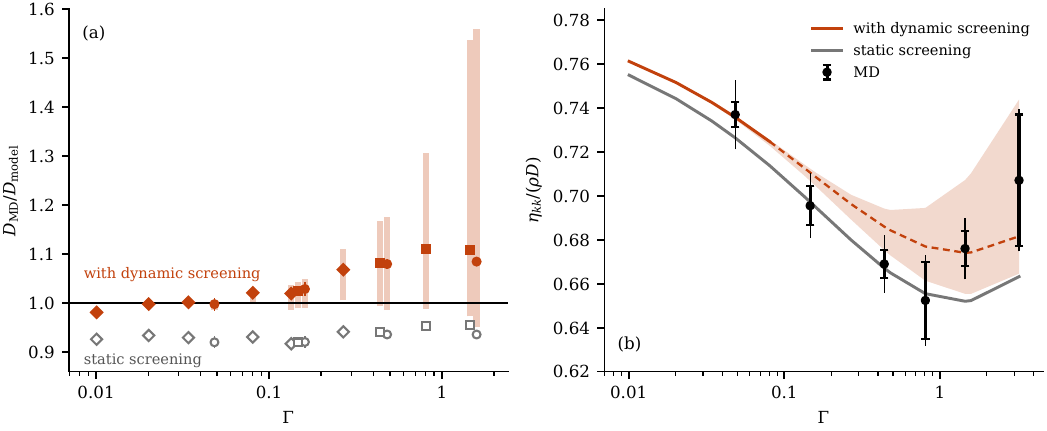}
\caption{Effect of dynamic screening. (a) $D_{\rm MD}/D_{\rm model}$ for the hybrid model with static screening (open symbols) and with the Lenard--Balescu correction to the far field (filled symbols). Diamonds: flow relaxation; circles: VACF, $N=10^5$; squares: Green--Kubo sets. (b) Ratio $\eta_{kk}/(\rho D)$. Thick error bars are statistical; thin ones include the upper bound of the integration-limit error. In both panels the shading shows the change when $k_cr_c$ varies from $0.93$, half its matched value, to infinity, and all model values are converged Sonine expansions. The dynamic result in (b) is dashed where it depends strongly on $k_c$. For $0.15\le\Gamma\le0.8$ the static model agrees with MD in (b) only because its errors of $D$ and $\eta_{kk}$ in (a) and Fig.~\ref{fig:ratio} are nearly equal.}\label{fig:dyn}
\end{figure*}

\paragraph{Dynamic screening at weak coupling.} The far field of the hybrid model uses static Debye screening. To include dynamic screening, we replace the static dielectric function by the dynamic (Lenard--Balescu) one~\cite{LenardBalescu} for long wavelengths, $k<k_c$, and solve the kinetic equation with up to eight Sonine polynomials (Appendix~\ref{app:lb}). We choose $k_c$ such that the static integral equals the far-field logarithm of the model, which gives $k_cr_c=1.85$ and introduces no fitted parameter. Dynamic screening increases the logarithm more for faster particles, so it changes both the size and the speed dependence of the collision rate.

For $\Gamma\le0.05$ the correction removes most of the error [Fig.~\ref{fig:dyn}(a)]. The ratio $D_{\rm MD}/D_{\rm model}$ changes from $0.934$, $0.929$, and $0.920$ to $0.998$, $1.002$, and $0.998$ at $\Gamma=0.020$, $0.034$, and $0.048$. The result is insensitive to $k_c$: between $k_cr_c=0.93$ and $k_c\to\infty$ these ratios change by at most $1.5\%$. The kinetic viscosity at $\Gamma=0.048$ changes in the same way, from $\eta_{kk,\rm MD}/\eta_{kk,\rm model}=0.934$ to $1.000$. The time dependence of the VACF at $\Gamma=0.048$ is also reproduced, not only its integral (Fig.~\ref{fig:decay} in Appendix~\ref{app:lb}). At $\Gamma=0.010$ the ratio changes from $0.926$ to $0.981\pm0.008$. The remaining $1.9\%$ is about two standard deviations. The corrections for the soft core, the time step, and the numerical heating are too small to account for it. The periodic box changes the model value by $0.2\%$, in the direction that widens the difference, and the finite flow changes the dynamic correction by less than $0.1\%$. We have not identified the origin of the difference.

\paragraph{Dynamic screening at moderate coupling.} For $\Gamma\ge0.08$ the same correction is too large. $D_{\rm MD}/D_{\rm model}$ becomes $1.02$--$1.03$ for $0.08\le\Gamma\le0.16$ and $1.07$--$1.11$ for $0.27\le\Gamma\le1.6$, and it depends increasingly on $k_c$. This is plausible, because $\lambda_D$ becomes comparable to $a$ and the separation into an unscreened inner part and a collective outer part loses its meaning. The calculated effect of dynamic screening on $D$ grows from $6\%$ at $\Gamma=0.01$ to $12\%$ at $\Gamma=0.27$, while the difference between MD and the static model stays at $5$--$9\%$. If the calculated effect is realistic there, an effect of the opposite sign grows with $\Gamma$. One candidate is the far field itself, whose expressions are used for slow collisions outside the conditions of their derivation (Sec.~\ref{sec:far}); we have not separated it. For this reason we keep static screening in the model and use dynamic screening only to explain its error at weak coupling.

The ratio $\eta_{kk}/(\rho D)$ alone does not reveal this [Fig.~\ref{fig:dyn}(b)]. For $0.15\le\Gamma\le0.8$ it agrees with the static model because the errors of $D$ and $\eta_{kk}$ are equal, not because static screening is correct there. The agreement does not depend on the integration limit: at $\Gamma=0.44$ the ratio of the times in which $\bar\Pi$ and $Z$ decay to one half is $0.657\pm0.004$ in MD, $0.666$ with static screening, and $0.684$ with dynamic screening. At $\Gamma=0.048$ the ratio does not decide between the two, and at $\Gamma=1.45$ its agreement with the dynamic result is accidental, because $D$ and $\eta_{kk}$ are then each underestimated by about $10\%$.

\paragraph{Meaning of $r_c=a$.} The Wigner--Seitz sphere contains one particle on average. The choice $r_c=a$ therefore solves without approximation the part of a collision in which the pair is, on average, not disturbed by a third particle, and treats the rest collectively. That the error is nearly independent of $\Gamma$ with this choice, while it drifts by $25\%$ with $r_c=n^{-1/3}$, is consistent with this picture. It does not prove it, because we compared only two lengths.

\paragraph{Use of the model.} The inner cross sections are elementary functions of the relative speed, and the far field needs only the functions $G$ and $Y$ of $r_c/\lambda_D$. The model can therefore be used without integrating orbits, both in Monte Carlo collision routines for particle simulations~\cite{Angus2025} and in hydrodynamic codes that need $D$ and $\eta_{kk}$. The implosion study of Ref.~\cite{Vold2015}, for example, assumed a constant logarithm of about $5$ for the ion collisions that determine the viscosity. In our simulations the logarithms required by $D$ and $\eta_{kk}$ are $4.3$ and $4.7$ at $\Gamma=0.05$, and $2.6$ and $3.1$ at $\Gamma=0.15$. A constant thus misses both the change with $\Gamma$ and the difference between the two coefficients, and the model gives both.

The range of the model also covers ion coupling parameters reached in ultracold neutral plasmas. There an optical pump--probe technique gives $Z(t)$ and $D$ from the relaxation of the average ion velocity~\cite{Strickler2016}, which is the laboratory counterpart of the flow relaxation in Sec.~\ref{sec:Dmd}. Both applications need extensions that we have not tested. In ultracold plasmas the ions are weakly screened by the electrons, and in ICF mixing layers the ions differ in charge and mass. The cross sections hold for arbitrary pairs, but the choice of $r_c$ has been tested only for a single species in a uniform background.

\section{Conclusions}
We have derived transport cross sections from partial Rutherford scattering, in which the Coulomb orbit is followed only within a finite distance $r_c$. The inner parts are elementary functions. The far field outside $r_c$ is treated as a screened small-angle deflection and adds a term that depends only on $r_c/\lambda_D$. At weak coupling the Coulomb logarithm is independent of $r_c$ and reduces to the known result for the Debye potential.

With $r_c$ equal to the Wigner--Seitz radius, the model overestimates the self-diffusion coefficient of the one-component plasma by $5$--$9\%$ for $0.01\le\Gamma\le3.2$, with no fitted parameter. In MD, diffusion and kinetic viscosity require effective Coulomb logarithms that differ by $10$--$24\%$, which no single logarithm provides. The model gives this difference: its ratio $\eta_{kk}/(\rho D)$ agrees with MD to within $1.5\%$ at the four state points with $0.048\le\Gamma\le0.8$. In that range the remaining error is a factor nearly common to $D$ and $\eta_{kk}$, consistent with a logarithm that is too small overall. At weak coupling this error is shared by static Debye screening in general, and dynamic screening explains it: with the Lenard--Balescu correction to the far field, $D$ agrees with MD to within $1\%$ at the three state points with $0.02\le\Gamma\le0.05$, and so does $\eta_{kk}$ at $\Gamma=0.048$, the only point in this range where we measured it. At $\Gamma=0.010$ a difference of $1.9\%$ remains. For $\Gamma\ge0.08$ the same correction is too large, and the nearly constant error of the static model there is not explained; the use of the far-field expressions for slow collisions is one candidate. At $\Gamma=1.45$ the measured ratio exceeds the model by $3.7\%$ and at $\Gamma=3.2$ by $6.6\%$ (only $1.5$ standard deviations), which may mark the beginning of the departure seen above $\Gamma\approx3$. Because its cross sections are closed forms, the model can supply ion diffusion and viscosity to Monte Carlo and hydrodynamic calculations in this range of coupling. Mixtures and electron screening remain to be tested.

\begin{acknowledgments}
This material is based upon work supported by KOREA HYDRO \& NUCLEAR POWER CO., LTD (2024-Tech-17), by grants from the National Research Foundation of Korea (NRF) funded by the Korea government (MSIT) (Nos.\ RS-2024-00337575, RS-2026-25545529, RS-2026-25536992), and by the Brain Pool program funded by the Ministry of Science and ICT through the National Research Foundation of Korea (RS-2024-00409580). The simulations were performed on the KISTI supercomputer ``Hangang'' during its beta service, with access provided through the K-Moonshot projects RS-2026-25545529 and RS-2026-25536992.
\end{acknowledgments}

\section*{Data availability}
The data that support the findings of this article will be made openly available on Zenodo upon journal submission. They comprise a Python implementation of the model, tables of the cross sections, the values behind all tables and figures, the averaged correlation and relaxation functions of the simulations, and the simulation conditions.

\appendix
\section{Scattering angle inside the sphere}\label{app:chi}
We work in the center-of-mass frame with reduced mass $m_{ab}$ and $\kappa=q_aq_b>0$. The force is Coulombic for $r<r_c$ and zero outside. The interaction potential is therefore $\kappa(1/r-1/r_c)$ for $r<r_c$ and zero for $r>r_c$. The particle enters the sphere with the relative speed $u$ and impact parameter $b<r_c$. Inside the sphere its orbit is that of the potential $\kappa/r$, because a constant shift of the potential does not change the force. Measured with the potential $\kappa/r$, the energy and the angular momentum are
\begin{equation}
E=\tfrac12m_{ab}u^{2}+\frac{\kappa}{r_c},\qquad J=m_{ab}ub .
\end{equation}
The repulsive branch of the orbit is
\begin{equation}
\begin{gathered}
r(\varphi)=\frac{p}{e\cos\varphi-1},\\ p=\frac{J^{2}}{m_{ab}\kappa}=\frac{b^{2}}{b_0},\\ e^{2}=1+\frac{2EJ^{2}}{m_{ab}\kappa^{2}}=1+\frac{b^{2}}{b_0^{2}}+\frac{2b^{2}}{b_0r_c},
\end{gathered}
\end{equation}
with $\varphi$ measured from the direction of closest approach. The orbit crosses $r=r_c$ at $\varphi=\pm\varphi_c$ with
\begin{equation}
c\equiv\cos\varphi_c=\frac{1}{e}\left(1+\frac{p}{r_c}\right),\qquad
s\equiv\sin\varphi_c=\frac{b}{b_0e}\sqrt{1-\hat b^{2}},
\end{equation}
where the second relation follows from $e^{2}-(1+p/r_c)^{2}=(b^{2}/b_0^{2})(1-\hat b^{2})$ and $\hat b=b/r_c$.

At the exit point the velocity makes an angle $\psi$ with the radial direction, given by $\tan\psi=r\,d\varphi/dr$. Differentiating the orbit, $dr/d\varphi=r^{2}e\sin\varphi/p$, so $\tan\psi=p/(r_ces)$. The outgoing direction is $\varphi_c+\psi$ from the symmetry axis, and by symmetry the incoming direction is its mirror image, so the deflection angle is
\begin{equation}
\begin{gathered}
\chi=\pi-2(\varphi_c+\psi),\\ \cot\frac{\chi}{2}=\tan(\varphi_c+\psi)=\frac{s/c+p/(r_ces)}{1-p/(r_cec)} .
\end{gathered}
\end{equation}
Using $ecr_c=r_c+p$, the denominator becomes $r_c/(ecr_c)$ and the numerator $r_c(e-c)/(ecsr_c)$, so
\begin{equation}
\cot\frac{\chi}{2}=\frac{e-c}{s}.
\end{equation}
Finally $e-c=(e^{2}-1-p/r_c)/e=(b^{2}/b_0^{2})(1+b_0/r_c)/e$, and with the expression for $s$,
\begin{equation}
\cot\frac{\chi}{2}=\frac{b}{b_0}\left(1+\frac{b_0}{r_c}\right)\frac{1}{\sqrt{1-\hat b^{2}}}=\frac{(1+\ell)\,\hat b}{\sqrt{1-\hat b^{2}}},\qquad\ell=\frac{r_c}{b_0},
\end{equation}
which is Eq.~\eqref{eq:chi}. For $r_c\to\infty$, $\psi\to0$ and $\varphi_c\to\arccos(1/e)$, which recovers Rutherford's $\tan(\chi/2)=b_0/b$.

\section{Corrections to the flow-relaxation data}\label{app:flow}
\paragraph{Finite flow and heating.} The friction between two drifting Maxwellians is weaker than its linear value, and the dissipated flow energy raises $T$ by up to $1.3\%$. We averaged $\sigma^{(1)}_{\rm hyb}(u)$ over the relative velocities of the two drifting distributions and integrated the relaxation with both effects. This gives a factor $0.981$--$0.987$ for $D$. The two effects contribute about equally.

\paragraph{Soft core and time step.} A pair reaches $r_{\min}$ only if $r_{\min}>2b_0(u)$, that is, only if it is fast enough. The effect depends on $r_{\min}/b_0$, where $b_0=q^{2}/(3T)$ as in Sec.~\ref{sec:far}. We computed the deflection by the softened potential and the resulting reduction of $\Omega^{(1,1)}$. For $r_{\min}/b_0\le0.6$, which holds for all simulations with $\Gamma>0.035$, the reduction is below $0.02\%$. For the flow-relaxation simulations at $\Gamma=0.010$, $0.020$, and $0.034$, with $r_{\min}/b_0=1.4$, $2.4$, and $1.4$, it is $0.3\%$, $1.9\%$, and $0.4\%$, and we correct $D$ for it. As a test, we compared 64 pairs of simulations at $\Gamma=0.020$ with the same initial states and time step but values of $r_{\min}$ that differ by a factor of $3.3$. With the smaller $r_{\min}$ the relaxation time is shorter by $0.7\pm1.3\%$. This agrees with the calculated $1.9\%$ within one standard deviation, but it does not differ from zero either.

The time step resolves close encounters well in all sets but one. At $\Gamma=0.010$ a particle with speed $\sqrt{T/m}$ travels $0.96\,b_0$ in one step. Integrating isolated binary collisions with the integrator of the simulations shows that this lowers $D$ by $0.4\%$, for which we also correct. The same calculation accounts for the numerical heating of this set, $7\times10^{-4}$ of the kinetic energy over the record, whose effect on $D$ is about $0.1\%$. At $\Gamma=0.020$ the step is $0.24\,b_0$ and the effect on $D$ is below $0.1\%$.

\paragraph{Slow late decay.} Because slow particles collide more often than fast ones, the relaxation is not a single exponential, and the decay slows at late times. An exponential fitted to the early decay therefore underestimates the integral. We measured this deficit by truncating VACF records at the same values of $\ln Z$: it is $2.4$--$3.3\%$ at $\Gamma=0.048$ and $1.4$--$2.0\%$ at $\Gamma=0.15$ and $0.16$. We compared it with the relaxation $Z(t)$ calculated from eight Sonine polynomials. With the hybrid cross sections the calculated deficit is too large, by a factor of $1.6$ at $\Gamma=0.048$ and $2.1$ at $\Gamma\approx0.15$. With dynamic screening included (Sec.~\ref{sec:discussion} and Appendix~\ref{app:lb}) the measured deficit is $0.86$--$0.91$ of the calculated one at all three state points. We therefore correct with the latter calculation, multiplied by $0.86$--$1$. The midpoint is the correction and the half-range its systematic error (Table~\ref{tab:flow}). This correction thus uses the same calculation with which $D$ is compared in Sec.~\ref{sec:discussion}. Using instead the relaxation with static screening, multiplied by $0.64$--$1$, would raise $D$ by $0.5$--$0.8\%$ for $\Gamma\le0.034$, where no VACF record is available.

\section{Linear response for the anisotropy relaxation}\label{app:lr}
The preparation of Sec.~\ref{sec:p5e} gives, to first order in $\delta$, the distribution $f_0\propto\exp[-(H-\lambda Q)/T]$ with $Q=\tfrac13\Pi$ and $\lambda=\delta$. Since $Q$ depends only on velocities, the positions remain those of equilibrium. To first order in $\lambda$, any observable $B$ responds as
\begin{equation}
\langle B(t)\rangle-\langle B\rangle_{\rm eq}=\frac{\lambda}{T}\langle B(t)\,Q(0)\rangle_{\rm eq},
\end{equation}
because $\langle Q\rangle_{\rm eq}=0$. Setting $B=\Pi$ and dividing by the value at $t=0$ gives
\begin{equation}
\hat\Pi(t)=\frac{\langle\Pi(t)\Pi(0)\rangle_{\rm eq}}{\langle\Pi^{2}\rangle_{\rm eq}} .
\end{equation}
The Maxwell distribution gives $\langle\Pi^{2}\rangle=3NT^{2}$, and isotropy gives $\langle\Pi(t)\Pi(0)\rangle=3\langle K_{xy}(t)K_{xy}(0)\rangle$. With these two relations the Green--Kubo expression $\eta_{kk}=(VT)^{-1}\int\langle K_{xy}(t)K_{xy}(0)\rangle dt$ becomes Eq.~\eqref{eq:etakk}.

Beyond first order, write $\Pi_\pm(t)=\pm\delta\,p_1(t)+\delta^{2}p_2(t)+p_c(t)$, where $p_c$ is any anisotropy already present in the initial configuration, and normalize by $\pm\delta\,p_1(0)$. The terms with $p_2$ and $p_c$ have opposite signs in $\hat\Pi_+$ and $\hat\Pi_-$, so they vanish in the pair mean. The remaining correction is of relative order $\delta^{2}$. At $\Gamma=1.45$ it is not resolved: halving $\delta$ changes $\eta^*_{kk}$ from $0.828$ to $0.799$, a difference of $0.029\pm0.032$.

\section{Dynamic screening}\label{app:lb}
In the Lenard--Balescu collision operator the integral over the magnitude of the wavevector is $\int dk\,k^{-1}|\varepsilon(k,\mathbf k\cdot\mathbf v)|^{-2}$; the Landau operator has $\varepsilon=1$. For a Maxwellian OCP the dielectric function is
\begin{equation}
\begin{gathered}
\varepsilon(k,\omega)=1+\frac{k_D^{2}}{k^{2}}\mathcal R(w),\\ \mathcal R(w)=1+wZ_p(w),\qquad w=\frac{\omega}{kv_T},
\end{gathered}
\end{equation}
with $k_D=1/\lambda_D$, $v_T=\sqrt{2T/m}$, and the plasma dispersion function $Z_p(w)=\pi^{-1/2}\int dt\,e^{-t^{2}}/(t-w)$ (defined for ${\rm Im}\,w>0$ and continued to the real axis). Static Debye screening corresponds to $\mathcal R=1$. The wavenumber integrals up to a cutoff $k_c$ are
\begin{align}
I_{\rm dyn}(k_c,w)&=\int_0^{k_c}\frac{k^{3}\,dk}{|k^{2}+k_D^{2}\mathcal R(w)|^{2}},\\
I_{\rm sta}(k_c)&=\int_0^{k_c}\frac{k^{3}\,dk}{(k^{2}+k_D^{2})^{2}}\nonumber\\&=\frac12\left[\ln(1+\zeta)+\frac{1}{1+\zeta}-1\right],
\end{align}
with $\zeta=k_c^{2}/k_D^{2}$. Writing $\mathcal R=\mathcal R_r+i\mathcal R_i$ and $z=k^{2}/k_D^{2}$,
\begin{equation}
\begin{gathered}
I_{\rm dyn}=\frac12\left[\mathcal F(\zeta)-\mathcal F(0)\right],\\ \mathcal F(z)=\frac12\ln\left[(z+\mathcal R_r)^{2}+\mathcal R_i^{2}\right]-\frac{\mathcal R_r}{\mathcal R_i}\arctan\frac{z+\mathcal R_r}{\mathcal R_i}.
\end{gathered}
\end{equation}
The delta function $\delta(\mathbf k\cdot(\mathbf v-\mathbf v'))$ of the collision operator gives both particles the same $w=\hat{\mathbf k}\cdot\mathbf v/v_T$, whose distribution for two Maxwellians is $P(w)=\sqrt{2/\pi}\,e^{-2w^{2}}$. We expand the perturbation of the distribution function in Sonine polynomials $S_p(c^{2})$ with $\mathbf c=\mathbf v/v_T$, of order $\frac32$ for $D$ and $\frac52$ for $\eta$, scaled such that all terms of the expansion have the same norm. Let $M_{pq}$ be the matrix of the linearized collision operator, normalized such that $M_{00}$ is the logarithm of the first approximation ($\bar L$ for $D$); each coefficient is proportional to $(M^{-1})_{00}$. Dynamic screening adds
\begin{equation}
\begin{gathered}
\Delta_{pq}=\int_{-\infty}^{\infty}dw\,P(w)\left[I_{\rm dyn}(k_c,w)-I_{\rm sta}(k_c)\right]h_{pq}(w),\\
h_{pq}(w)=\left\langle\mathbf a_p\cdot\mathbf a_q\right\rangle_\perp,\qquad \mathbf a_p=\frac{\partial}{\partial c_z}\left[S_p(c^{2})\,\mathbf c\right]
\end{gathered}
\end{equation}
to the matrix for $D$. Here $\hat{\mathbf z}=\hat{\mathbf k}$, $c_z=w$, and $\langle\,\rangle_\perp$ is the Maxwellian average over the perpendicular components. For $\eta$, $\mathbf a_p$ is replaced by the difference between the two particles of the tensors $\partial_{c_z}[S_p(c^{2})(\mathbf c\mathbf c-\tfrac13c^{2}\mathbf 1)]$, with $h_{pq}$ normalized such that $\int P\,h_{00}\,dw=1$. Without the factor in square brackets, $h_{pq}$ gives the Landau matrix.

In both cases $h_{00}=1$ for every $w$, so the logarithm of the first approximation increases by the same amount $\Delta\equiv\Delta_{00}$ for $D$ and for $\eta$. For $k_c\to\infty$, $\Delta\to0.199$. The higher elements weight large $w$, where $I_{\rm dyn}$ is largest. They reduce $f_D$ from $1.118$ to $1.083$ and $f_\eta$ from $1.108$ to $1.080$ at $\Gamma=0.048$. The first approximation alone would give a reduction of $D$ by $4.8\%$ there; the converged result is $7.8\%$. We used eight Sonine polynomials for $D$ and six for $\eta$; four already give the same result to $10^{-4}$. An independent calculation with two polynomials gives the same reduction of $D$ to within $0.1\%$.

The inner part of the hybrid model contains no screening. We therefore apply the correction only to the far field, and we choose $k_c$ such that the static integral reproduces the far-field logarithm of the model,
\begin{equation}
I_{\rm sta}(k_c)=\tfrac12\left[G(y_c)+2Y(y_c)\right].
\end{equation}
At weak coupling the right-hand side becomes $\ln(2\lambda_D/r_c)-\gamma_E=\ln(1.123\lambda_D/r_c)$ and the left-hand side $\ln(k_c\lambda_D)-\tfrac12$, so $k_cr_c=1.123\,e^{1/2}=1.85$. Solving the condition at finite coupling gives $k_cr_c=1.86$, $1.87$, $1.89$, and $1.94$ at $\Gamma=0.0048$, $0.016$, $0.048$, and $0.16$, with $\Delta=0.198$, $0.195$, $0.186$, and $0.162$. This condition matches the size of the logarithm, not the orbit geometry. In the calculations we use the weak-coupling value $k_cr_c=1.85$ at all $\Gamma$. To show the sensitivity we also use $k_cr_c=0.93$ and $k_c\to\infty$: $D$ is then reduced by $6.8\%$ and $8.2\%$ at $\Gamma=0.048$, and by $7\%$ and $12\%$ at $\Gamma=0.16$, where $k_cr_c=1.85$ gives $10.5\%$. Constants of the Coulomb logarithm with dynamic screening were obtained in Refs.~\cite{KiharaAono1963,GouldDeWitt1967,WilliamsDeWitt1969,BPS2005}; the sharp restriction to $k<k_c$ used here is an approximation, and the correction contains only the linear response of the plasma.

\begin{figure}[t]\centering
\includegraphics[width=\columnwidth]{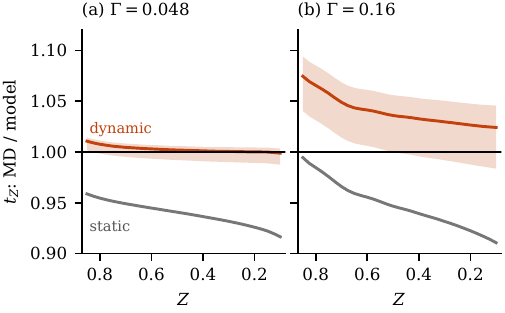}
\caption{Time $t_Z$ at which the normalized velocity autocorrelation function has decayed to the value $Z$ [Eq.~\eqref{eq:vacf}], MD ($N=10^5$) divided by the model, for static screening and with the Lenard--Balescu correction ($k_cr_c=1.85$). Time increases to the right. A horizontal line at 1 means that both the rate and the shape of the decay agree. Shading as in Fig.~\ref{fig:dyn}.}\label{fig:decay}
\end{figure}

Figure~\ref{fig:decay} compares the decay of the VACF with the relaxation $(e^{-Mt})_{00}$, with $M$ in units of the collision rate. This comparison involves no integration limit and no extrapolated tail. At $\Gamma=0.048$ the decay times with dynamic screening agree with MD to within $0.5\%$ from $Z=0.7$ to $0.1$, while with static screening the ratio falls from $0.95$ to $0.92$. At $\Gamma=0.16$ the calculation with dynamic screening is too fast by $2$--$5\%$ over the same range.

\end{document}